\documentclass[fleqn]{2026SCGE}
\usepackage{bm}
\usepackage{algorithm}
\makeatletter
\def\@copyright{}\def\@website{}
\makeatother
\usepackage{orcidlink}
\usepackage{enumitem}
\usepackage{multirow}
\usepackage{makecell}
\usepackage{xcolor}
\usepackage[normalem]{ulem}
\usepackage{soul}
\usepackage{mathrsfs}
\usepackage{tabularx}
\usepackage{booktabs}
\hypersetup{colorlinks=true,linkcolor=blue,citecolor=blue,urlcolor=blue}

\begin{document}
	\thispagestyle{empty}
	\ensubject{Astrophysics}
	\ArticleType{Article}
	\SpecialTopic{}
	\Year{}
	\Month{}
	\Vol{}
	\No{}
	\DOI{}
	\ArtNo{}
	\ReceiveDate{}
	\AcceptDate{}
	
	\title[Neutrino emission from Cygnus X-3]
	{A gamma-ray-informed time-dependent search for neutrino emission from Cygnus X-3}
	{A gamma-ray-informed time-dependent search for neutrino emission from Cygnus X-3}
	\author[1,2]{Rong-Lan Li\orcidlink{0009-0002-9585-0210}}{}
	\author[1,2,3]{Hao-Ning He\orcidlink{0000-0002-8941-9603}}{hnhe@pmo.ac.cn}
	\author[1,2]{Da-Ming Wei\orcidlink{0000-0002-9758-5476}}{}
	\author[4]{Jian Li}{}
	\author[5,6]{Ruo-Yu Liu}{}
	\AuthorMark{Li R L, et al.}
	\AuthorCitation{Li R L, He H N, Wei D M, et al.}
	\address[1]{Purple Mountain Observatory, Chinese Academy of Sciences, Nanjing 210023, China}
	\address[2]{School of Astronomy and Space Sciences, University of Science and Technology of China, Hefei 230026, China}
	\address[3]{Astrophysical Big Bang Laboratory (ABBL), RIKEN Pioneering Research Institute (PRI), 2-1 Hirosawa, Wako, Saitama 351-0198, Japan}
	\address[4]{Department of Astronomy, University of Science and Technology of China, Hefei 230026, China}
	\address[5]{School of Astronomy and Space Science, Nanjing University, Nanjing 210023, China}
	\address[6]{Key Laboratory of Modern Astronomy and Astrophysics, Nanjing University, Ministry of Education, Nanjing 210023, China}
	
	\abstract{LHAASO reported variable PeV $\gamma$-ray emission from the Galactic microquasar Cygnus X-3, with enhanced emission during the GeV high states identified by \emph{Fermi}-LAT and evidence for orbital modulation within those states. These observations motivate neutrino searches during the GeV-active periods and in orbital-phase intervals selected by the PeV $\gamma$-ray flux. Using 14 years of IceCube track data, we search for neutrino emission in each of the 15 GeV-active periods identified from the \emph{Fermi}-LAT light curve and in stacked analyses combining all 15 periods. We also conduct separate searches in the high-flux and low-flux orbital-phase intervals defined from the LHAASO KM2A orbital light curve, combining data across the 15 periods. No search shows a significant excess. The search in the high-flux orbital-phase interval yields a test statistic of zero, while the excess in the low-flux interval has $p=0.056$ after a trials correction for the two phase searches. We derive 90\% confidence-level upper limits on the neutrino flux. The limits remain well above the nominal neutrino flux predicted by the Jet-core model. For the coronal model, we obtain an upper limit on the proton injection luminosity of $1.26\times10^{37}~\mathrm{erg\,s^{-1}}$. Under the adopted model assumptions, this constraint suggests that protons accelerated in the corona alone may not account for the observed PeV $\gamma$-ray bump.} 
	\keywords{Keywords: Cygnus X-3, high-energy neutrinos, gamma-ray binaries, time-dependent searches; PACS: 95.85.Ry, 97.80.Jp, 98.70.Sa}
	
	\maketitle
	\begin{multicols}{2}

\section{Introduction}
\label{sec:intro}

Cygnus~X-3 is one of the most extreme accreting systems in the Galaxy. It is a high-mass X-ray binary at a distance of approximately 9~kpc~\cite{Reid:2023ksq}, in which a compact object orbits a Wolf--Rayet donor star every 4.8~hours~\cite{1972NPhS..239..123P}. The system exhibits complex variability tied to accretion-state changes, occasionally producing major flares in the radio and GeV $\gamma$-ray bands~\cite{Abdo:2009kfa,Corbel:2012yw}. Its relativistic jets, dense stellar wind, and intense radiation fields provide the ingredients for both $pp$ and $p\gamma$ interactions, making it a candidate site of hadronic acceleration and associated neutrino production~\cite{1973Natur.245..302B,1989A&A...214..203V,Sahakyan:2014apj,Wei:2025zkm}. 

The Large High Altitude Air Shower Observatory (LHAASO) has recently established it as the first variable PeV $\gamma$-ray source, with emission detected up to 3.7~PeV~\cite{LHAASO_CygX3}. The PeV flux is enhanced during the GeV high states identified by \emph{Fermi}-LAT, with the high-to-low-state difference significant at 8.6$\sigma$, and the PeV emission shows evidence for modulation at the 4.8-hour orbital period at a post-trial significance of 3.2$\sigma$. The PeV photon energies and the inferred binary-scale origin of the emission favor a hadronic interpretation~\cite{LHAASO_CygX3}. These observations motivate a search for associated high-energy neutrino emission as an independent probe of hadronic processes in Cygnus~X-3.

The long-term variability and orbital modulation observed by LHAASO motivate neutrino searches on two timescales. The enhanced PeV $\gamma$-ray emission during GeV high states provides an empirical basis for selecting GeV-active periods, without requiring the GeV emission itself to be hadronic. Several models of Cygnus~X-3 attribute the GeV and PeV photons to different emission components~\cite{Wei:2025zkm,Wan:2026cygx3,Zdziarski:2026counterjet}, and modeling of the contemporaneous GeV data disfavors the GeV emission zone as the main site of multi-PeV proton acceleration~\cite{Zhang:2026jpq}. 
The PeV orbital modulation may reflect phase-dependent hadronic interactions in the binary environment. Kachelriess and Lammert~\cite{Kachelriess:2025jtm} showed that the changing interaction geometry between accelerated hadrons and the companion star's anisotropic UV photon field can produce orbital modulation of the $p\gamma$ interaction rate and the associated $\gamma$-ray and neutrino emission. Zdziarski et al.~\cite{Zdziarski:2026counterjet} proposed a counterjet-dominated scenario in which the PeV $\gamma$-ray orbital modulation arises from changes in the target column densities along the hadron trajectories. The orbital-phase dependence of neutrino emission may nevertheless differ from that of the observed PeV $\gamma$-rays. 

Previous neutrino searches of Cygnus~X-3 have used orbital or multiwavelength information to search for neutrino emission~\cite{ANTARES:2014microquasars,IceCube:2011nvh,IceCube:2012sj,IceCube:2022xrb,Koljonen:2023xfn}. In particular, Koljonen et al.~\cite{Koljonen:2023xfn} searched a 10-year IceCube track sample during GeV flares and reported that the two events with the strongest spatial association occurred during short-lived GeV flares. More recently, the IceCube Collaboration~\cite{IceCube:2026xrb} performed multiwavelength-informed and periodic neutrino searches for Cygnus~X-3, finding no significant excess.

Motivated by the LHAASO observations, we search for neutrino emission from Cygnus~X-3 using 14 years of IceCube track data~\cite{Abbasi:2026ehs}. We identify 15 GeV-active periods from the \emph{Fermi}-LAT light curve and search for neutrino emission in each period and in a stack of all 15 periods. Within these periods, we use the LHAASO KM2A PeV $\gamma$-ray orbital light curve to define high-flux and low-flux phase intervals and conduct a separate search for each interval. We further compare the resulting neutrino flux limits with the nominal prediction of the Jet-core model~\cite{Wei:2025zkm} and use them to constrain the proton injection luminosity in the coronal model of Yang et al.~\cite{Yang:2026cygx3}. 

\section{Observational Data}
\label{sec:data}

\subsection{IceCube neutrino sample}
\label{sec:icecube}

We use the IceCube Second Track Data Release (IceTracks-DR2), covering the period from April 2008 to May 2022\footnote{\url{https://icecube.wisc.edu/science/data-releases/}}~\cite{Abbasi:2026ehs}. Compared with the IceTracks-DR1 sample~\cite{IceCube:2021xar}, this release extends the observation period by four years and incorporates updated event selection, improved detector calibration, and revised detector response functions. We use four analysis samples corresponding to the IC40, IC59, IC79, and IC86 detector configurations. For each event, the dataset provides the reconstructed direction $(\alpha,\delta)$, angular uncertainty $\sigma$, reconstructed muon energy $E_{\mathrm{rec}}$, and arrival time $t$. The release also provides the neutrino effective area $A_{\mathrm{eff}}(E_\nu,\delta_\nu)$, energy-smearing response, and good-run intervals for each sample. We use these quantities to construct the time-dependent likelihood and calculate the expected signal yield.

\subsection{\emph{Fermi}-LAT observations}
\label{sec:fermi}

The Large Area Telescope (LAT) on board the \emph{Fermi} Gamma-ray Space Telescope~\cite{Atwood:2009LAT} provides long-term monitoring of the $\gamma$-ray emission from Cygnus~X-3. We analyzed Pass~8 CLEAN-class events collected between MJD~54682.7 and 59722.8, covering the period of overlap with IceTracks-DR2. We selected events with energies between 0.1 and 100~GeV within a $10^{\circ}$ region of interest centered on Cygnus~X-3, adopted the \texttt{P8R3\_CLEAN\_V3} instrument response functions, and imposed a maximum zenith angle of $90^{\circ}$. The background model included sources from the 4FGL-DR4 catalogue~\cite{Fermi-LAT:2019yla,Ballet:2023qzs}, the Galactic diffuse emission model \texttt{gll\_iem\_v07}, and the isotropic component \texttt{iso\_P8R3\_CLEAN\_V3\_v1}~\cite{FSSC:LATDataSelection,FSSC:LATBackgroundModels}. We first performed a binned likelihood analysis over the full observation period to obtain the best-fitting source model. This model was then used to initialize the likelihood analysis in each time bin when constructing the light curve in Sect.~\ref{sec:GeV_information}.

\subsection{LHAASO observations}
\label{sec:lhaaso}

LHAASO detected variable ultra-high-energy $\gamma$-ray emission from Cygnus~X-3 up to 3.7~PeV, with an overall significance of approximately $10\sigma$ in the full KM2A data set~\cite{LHAASO_CygX3}. The KM2A observations span December 2019 to July 2024. When the data were restricted to the GeV high states selected from the \emph{Fermi}-LAT light curve, the PeV signal reached a significance of $11.5\sigma$, compared with $<2\sigma$ during the GeV low state. Using the KM2A data collected during the GeV high states, LHAASO constructed an orbital phase-folded light curve with eight phase bins at energies $\geq 0.1$~PeV. The modulation had a post-trial significance of $3.2\sigma$ relative to a constant-flux hypothesis. We use these phase-binned measurements to define the orbital-phase intervals adopted in our neutrino searches.

\section{Gamma-ray-informed Temporal Selections}
\label{sec:gamma-ray_template}

We identify the GeV-active periods of Cygnus~X-3 from the \emph{Fermi}-LAT light curve. We use the LHAASO KM2A PeV $\gamma$-ray orbital light curve to define the high-flux and low-flux orbital-phase intervals. Both temporal selections are determined independently of the IceCube data.

\subsection{GeV-active periods}
\label{sec:GeV_information}

\begin{figure*}[t]
	\centering
	\includegraphics[width=0.98\textwidth]{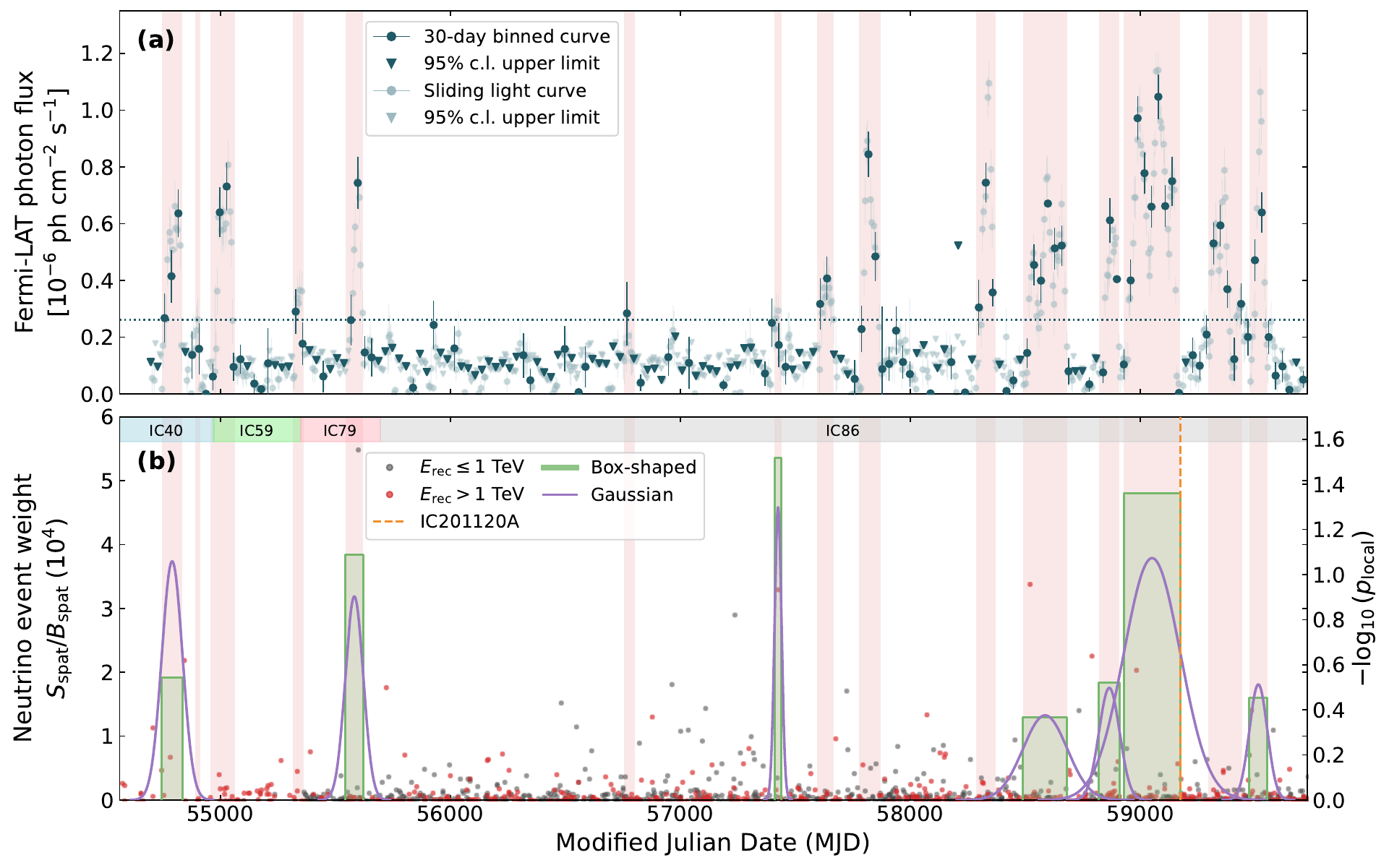}
	\caption{GeV light curve of Cygnus~X-3 and results of the individual active-period neutrino searches.
	\textbf{(a)} The 0.1--100~GeV \emph{Fermi}-LAT light curve. Dark-blue and light-blue points show measurements from non-overlapping 30-day bins and 30-day sliding windows shifted in steps of 6 days, respectively. Downward triangles indicate 95\% CL upper limits. The dotted line marks the activity threshold, $F_{\gamma,{\rm thr}}$, and the light-pink shaded intervals show the 15 GeV-active periods.
	\textbf{(b)} Spatial event weights, $S_i^{\rm spat}/B_i^{\rm spat}$ (left axis), for IceCube events reconstructed within $3^\circ$ of Cygnus~X-3. Red and gray points indicate events with reconstructed muon energies $E_{\rm rec}>1$~TeV and $E_{\rm rec}\leq1$~TeV, respectively. The colored strips at the top indicate the IceCube detector configurations. The orange dashed line marks the arrival time of IC201120A. For each active period, the height of the green box and the peak of the purple Gaussian curve represent the individual-period $-\log_{10}(p_{\rm local})$ values (right axis) for the box-shaped and Gaussian searches, respectively.}
	\label{fig:lightcurve}
\end{figure*}

Following the sliding-window approach adopted by LHAASO, we generated a $0.1$--$100$~GeV \emph{Fermi}-LAT light curve using 30-day windows shifted in steps of 6 days~\cite{LHAASO_CygX3}. In each time window, the normalizations of sources within $5^\circ$ of Cygnus~X-3 were allowed to vary. The spectral-shape parameters of Cygnus~X-3 and variable sources within this radius were also free, as were the normalizations of the Galactic and isotropic diffuse components. All remaining parameters were fixed to their full-interval best-fitting values. The analysis produced 836 overlapping time windows, of which 474 satisfied ${\rm TS}\geq4$. We adopt photon flux measurements for the windows with ${\rm TS}\geq4$ and calculate 95\% confidence-level (CL) flux upper limits for the remaining windows. We adopt the mean of the best-fitting fluxes in the windows with ${\rm TS}\geq4$ as the activity threshold,
\begin{equation}
	F_{\gamma,{\rm thr}}=2.61\times10^{-7}\,{\rm ph\,cm^{-2}\,s^{-1}}.
\end{equation}
For each interval in which the flux exceeds the threshold, we define the start and end of the active period as the times of the nearest local flux minima below the threshold on either side of the interval. Adjoining intervals were merged, yielding 15 GeV-active periods, listed in Table~\ref{tab:gm_active_periods} and marked by the light-pink areas in Figure~\ref{fig:lightcurve}. The first three GeV high states identified by LHAASO~\cite{LHAASO_CygX3} occur within the IceTracks-DR2 observation period and span MJD~58921.7--59179.7, 59275.7--59419.7, and 59473.7--59569.7, respectively. They correspond to periods 13--15 in our selection, although the adopted boundaries differ. 
The mean photon flux of each active period, $\langle F_\gamma\rangle_j$, was calculated by integrating the sliding-window best-fitting fluxes using the trapezoidal rule and dividing by the period duration. For windows with ${\rm TS}<4$, we used the best-fitting fluxes rather than the reported upper limits. Because the boundaries extend to below-threshold minima, the mean flux over an active period may be lower than $F_{\gamma,{\rm thr}}$.

\begin{table}[H]
	\centering
	\small
	\begin{threeparttable}
		\caption{GeV-active periods identified from the $0.1$--$100$~GeV \emph{Fermi}-LAT light curve using 30-day sliding windows with a 6-day step. The mean photon flux $\langle F_\gamma\rangle_j$ is the time average of the best-fitting flux within each active period.}
		\label{tab:gm_active_periods}
		\vspace{6pt}
		\setlength{\tabcolsep}{6pt}
		\begin{tabular}{ccccc}
			\toprule
			Period & $t_{\rm start}$ & $t_{\rm end}$ & Duration ($T_{W,j}$) &
			$\langle F_\gamma\rangle_j$ \\
			& (MJD) & (MJD) & (days) &
			($10^{-7}\,{\rm ph\,cm^{-2}\,s^{-1}}$) \\
			\midrule
			1  & 54745.7 & 54835.7 &  90 & 4.28 \\
			2  & 54889.7 & 54913.7 &  24 & 1.85 \\
			3  & 54955.7 & 55063.7 & 108 & 4.16 \\
			4  & 55315.7 & 55363.7 &  48 & 2.48 \\
			5  & 55543.7 & 55621.7 &  78 & 3.85 \\
			6  & 56755.7 & 56803.7 &  48 & 1.51 \\
			7  & 57409.7 & 57439.7 &  30 & 2.03 \\
			8  & 57595.7 & 57667.7 &  72 & 2.93 \\
			9  & 57775.7 & 57871.7 &  96 & 4.82 \\
			10 & 58285.7 & 58369.7 &  84 & 5.12 \\
			11 & 58489.7 & 58681.7 & 192 & 4.18 \\
			12 & 58819.7 & 58909.7 &  90 & 3.44 \\
			13 & 58927.7 & 59173.7 & 246 & 6.29 \\
			14 & 59293.7 & 59443.7 & 150 & 3.85 \\
			15 & 59473.7 & 59551.7 &  78 & 4.73 \\
			\bottomrule
		\end{tabular}
	\end{threeparttable}
\end{table}

\subsection{Orbital-phase intervals of high and low PeV $\gamma$-ray flux}
\label{sec:PeV_information}

We define the high-flux and low-flux orbital-phase intervals from the eight equal-width bins in the LHAASO KM2A orbital light curve reported in Figure~2b of Ref.~\cite{LHAASO_CygX3}, retaining the original bin edges as the interval boundaries. The arithmetic mean of the normalized fluxes in the seven bins with flux measurements is $\bar{F}_{\rm det}=0.558$. Bin 4 is excluded from this average because only an upper limit is reported. Bins 8, 1, 2, and 3 have measured fluxes above this mean and define the high-flux interval, $\phi\in[0.875,1)\cup[0,0.375)$. The remaining bins, 4--7, define the low-flux interval, $\phi\in[0.375,0.875)$. The upper limit for bin 4 lies below the mean flux of the seven bins with measured fluxes. Including bin 4 in the mean would not change the assignment of bins to the two intervals.

We calculate each IceCube event's orbital phase after applying a Solar-system barycentric correction to its arrival time. We adopt a quadratic orbital ephemeris in which the time of phase zero for orbital cycle $n$ is
\begin{equation}
	T_n = T_0 + P_0 n + \frac{1}{2}\dot{P}P_0 n^2,
	\label{eq:orbital_ephemeris}
\end{equation}
where $n$ is the integer cycle number, $T_0$ is the reference epoch, $P_0$ is the orbital period at $T_0$, and $\dot P$ is the orbital-period derivative. Following the ephemeris adopted by LHAASO, we use $T_0=40949.384$~MJD, $P_0=0.19968476$~days, and $\dot{P}=5.42\times10^{-10}\ {\rm d\,d^{-1}}$~\cite{Bhargava:2017hzw,Zdziarski:2018dms}. For an event at barycentric time $t$, the orbital phase is
\begin{equation}
	\phi(t)=\frac{t-T_n}{T_{n+1}-T_n},
	\qquad
	T_n\leq t<T_{n+1}.
	\label{eq:orbital_phase}
\end{equation}
In Sect.~\ref{sec:pev_temporal_template}, we combine these orbital-phase intervals with the GeV-active periods to construct the temporal signal PDFs.

\section{Time-dependent Likelihood Analysis}
\label{sec:analysis}

\subsection{Unbinned likelihood framework}
\label{sec:time-dependent}

We search for neutrino emission from Cygnus~X-3 using the unbinned maximum-likelihood method for time-dependent point-source searches~\cite{Braun_2010}. We fix the source position at the LHAASO best-fitting direction, $(\alpha_{\rm src},\delta_{\rm src})=(308.10^\circ,40.92^\circ)$. For each spectral hypothesis, $\Phi(E_\nu)$ denotes the differential $\nu_\mu+\bar{\nu}_\mu$ flux. For the power-law searches, we parameterize it as $\Phi(E_\nu)=\Phi_0(E_\nu/1~{\rm TeV})^{-\Gamma}$, where $\Phi_0$ is the flux normalization at 1~TeV and $\Gamma$ is the spectral index.

For an adopted temporal hypothesis $\Theta_t$, the likelihood is
\begin{equation}
	\mathcal{L}(n_s,\Gamma\mid\Theta_t) =	\prod_k \prod_{i\in k} \left[\frac{n_s^k}{N_k}S_i^k(\Gamma,\Theta_t) + \left(1-\frac{n_s^k}{N_k}\right)B_i^k\right],
	\label{eq:like}
\end{equation}
where $N_k$ is the number of events in detector sample $k$. The quantities $S_i^k$ and $B_i^k$ are the signal and background probability density functions (PDFs) for event $i$, respectively. The total expected signal yield $n_s$ is distributed among the detector samples as $n_s^k=f_k n_s$, where $f_k$ is the fraction of the total expected signal assigned to sample $k$,
\begin{equation}
	f_k = \frac{t_k \int A_{\rm eff}^k(E_\nu,\delta_{\mathrm{src}}) \Phi(E_\nu) \,{\rm d}E_\nu}{\sum_{k^\prime} t_{k^\prime} \int  A_{\rm eff}^{k^\prime}(E_\nu,\delta_{\mathrm{src}}) \Phi(E_\nu) \,{\rm d}E_\nu},
	\label{eq:fk}
\end{equation}
where $A_{\rm eff}^k$ is the effective area for sample $k$ at the source declination, and $t_k$ is the integral of the adopted temporal profile over the good-run intervals of sample $k$.

The signal and background PDFs factor into spatial, energy, and temporal terms,
\begin{equation}
	S_i^k=S_i^{k,\rm spat}S_i^{k,\rm ener}S_i^{k,\rm temp},
	\quad
	B_i^k=B_i^{k,\rm spat}B_i^{k,\rm ener}B_i^{k,\rm temp}.
\end{equation}
The signal spatial PDF describes the consistency of a reconstructed event direction with the source position, while the signal energy PDF is constructed from the assumed spectrum and the IceTracks-DR2 detector response. The background spatial and energy PDFs are estimated from the data and account for their declination dependence. The construction and functional forms of the spatial and energy PDFs are described in Li et al.~\cite{LiRonglan_2025}. 

The signal temporal PDF follows the adopted time profile and is normalized over the good-run intervals of each sample. The background temporal PDF is uniform over the good-run intervals of each detector sample. The temporal hypotheses $\Theta_t$ are constructed using the $\gamma$-ray temporal information described in Sect.~\ref{sec:gamma-ray_template}, as detailed in the following subsections. 
For the power-law searches, we maximize the likelihood with respect to $n_s\geq0$ and $\Gamma$, with $1\leq\Gamma\leq5$. The test statistic (TS) for a deviation from the background-only hypothesis is
\begin{equation}
	{\rm TS} = 2\ln \left[ \frac{\mathcal{L}(\hat n_s,\hat\Gamma \mid \Theta_t)}{\mathcal{L}(n_s=0)} \right].
	\label{eq:ts}
\end{equation}

For each fixed spectral hypothesis, we maximize the likelihood with respect to $n_s$ and obtain the nominal 90\% CL upper limit $n_s^{90}$ by solving $-2\ln[\mathcal{L}(n_s^{90})/\mathcal{L}(\hat n_s)]=2.71$ on the upper side of the best-fitting signal yield $\hat n_s$. We convert $n_s^{90}$ to a flux-normalization upper limit by dividing by the expected signal yield for unit normalization. These limits are based on the asymptotic likelihood-ratio threshold.

\subsection{GeV-active period templates}
\label{sec:gev_temporal_templates}

We use the 15 GeV-active periods identified from the \emph{Fermi}-LAT light curve to construct temporal templates for the neutrino search, testing whether neutrino emission is preferentially associated with these episodes. This search is motivated by the LHAASO report of enhanced PeV $\gamma$-ray emission during the GeV high states identified by \emph{Fermi}-LAT~\cite{LHAASO_CygX3}. We assume that the observed GeV--PeV association also applies to earlier GeV-active periods. 

Given the limited information on the neutrino emission profile within each active period, we adopt two simple phenomenological temporal profiles, namely a box-shaped profile and a Gaussian profile~\cite{Braun_2010}. For each active period $j$, with central time $T_{0,j}$ and duration $T_{W,j}$, the profiles are
\begin{equation}
	\begin{aligned}
		& S_{j,\mathrm{box}}^{\rm{temp}}(t) = 1/T_{W,j}, \quad T_{0,j}-T_{W,j}/2 \leq t \leq T_{0,j}+T_{W,j}/2, \\
		& S_{j,\mathrm{gauss}}^{\rm{temp}}(t) = \frac{1}{\sqrt{2\pi}\,(T_{W,j}/2)} \exp\left[ -\frac{(t-T_{0,j})^2}{2(T_{W,j}/2)^2} \right].
	\end{aligned}
\end{equation}
The box-shaped profile assumes a constant neutrino emission rate within the active period and zero emission outside it. The Gaussian profile is centered at $T_{0,j}$, with a standard deviation fixed to $T_{W,j}/2$, and extends beyond the period boundaries. We fit each period separately for the two temporal profiles using all events in each detector sample. The local $p$-value for each fit is estimated from the corresponding background-only TS distribution generated using the pseudo-experiment procedure described in Appendix~\ref{app:individual_trials}.

For each stacking hypothesis, we combine the temporal profiles of the 15 GeV-active periods in a single likelihood fit. The fit uses a total signal yield and a common spectral index across the periods, while the weights $\omega_j$ set their relative contributions to the stacked temporal profile. For each profile shape $x$, the normalized stacked temporal profile is
\begin{equation}
	G(t) = \frac{\sum_{j=1}^{15}\omega_j S_{j,x}^{\rm temp}(t)}{\sum_{j=1}^{15}\omega_j},
	\qquad
	x\in\{\mathrm{box},\mathrm{gauss}\}.
	\label{eq:stack}
\end{equation}
We consider two prescriptions for the relative weights. Duration weighting, $\omega_j=T_{W,j}$, assumes that the neutrino contribution from each period is proportional to its duration. GeV-fluence weighting, $\omega_j=\langle F_\gamma\rangle_jT_{W,j}$, assumes that these contributions are proportional to the measured GeV photon fluences. Since no source-specific prediction is available for the relative neutrino contributions across the periods, we adopt duration weighting as the baseline and GeV-fluence weighting as an alternative. For each detector sample, we normalize $G(t)$ over its good-run intervals to obtain the temporal signal PDF. 

For each stacking hypothesis, the differential neutrino flux is written as
\begin{equation}
	\Phi(E_\nu,t)=\Phi_0 \left(\frac{E_\nu}{1~{\rm TeV}}\right)^{-\Gamma} T_{\rm ref}G(t),
	\label{eq:stack_flux_norm}
\end{equation}
where $T_{\rm ref}=\sum_{j=1}^{15}T_{W,j}=1434~{\rm d}$ is the common reference duration adopted for all four stacking hypotheses. Here, $\Phi_0$ is the flux normalization at 1 TeV, defined over the full temporal profile, including the Gaussian tails. For each template, we calculate the expected signal yield by folding the assumed neutrino flux with the detector effective areas over the good-run intervals and obtain the corresponding flux upper limit $\Phi_{0,\Gamma}^{90}$.

\subsection{PeV-selected orbital-phase templates}
\label{sec:pev_temporal_template}

LHAASO reported evidence for orbital modulation of the PeV $\gamma$-ray emission from Cygnus~X-3~\cite{LHAASO_CygX3}. Within the 15 GeV-active periods, we search separately for neutrino emission in the high-flux and low-flux orbital-phase intervals defined in Sect.~\ref{sec:PeV_information}. 
Because the LHAASO observations cover only part of the 14-year interval considered here, we assume that the observed PeV orbital modulation pattern also applies to GeV-active periods without contemporaneous PeV observations.
\begin{equation}
	S_{q}^{\rm temp}(t) = \frac{I_{\rm active}(t) I_q[\phi(t)]}{\displaystyle\int_{\mathcal{G}} I_{\rm active}(t') I_q[\phi(t')] {\rm d}t'}, \quad q\in\{\mathrm{high},\mathrm{low}\}
	\label{eq:GeV_PeV_phase_tpdf}
\end{equation}
where $I_{\rm active}(t)$ is unity within the selected GeV-active periods and zero otherwise, $I_q[\phi(t)]$ is unity when the orbital phase $\phi(t)$ lies within the interval corresponding to $q$ and zero otherwise, and $\mathcal{G}$ denotes the good-run intervals of the IceCube sample under consideration. This template assumes a constant neutrino flux within the selected orbital-phase interval during the GeV-active periods and zero flux otherwise.

\section{Results}
\label{sec:results}

\subsection{Neutrino searches during the GeV-active periods}
\label{sec:results_gev}

For the individual-period searches, the largest test statistics are ${\rm TS}=4.32$ for the box-shaped profile and ${\rm TS}=3.38$ for the Gaussian profile. Both occur in the seventh active period, with local $p$-values of 0.03 and 0.05, respectively. After a trials correction for the 30 searches across the 15 active periods and two temporal profiles, the largest observed TS has a $p$-value of 0.46. The individual-period searches therefore show no statistically significant excess. Figure~\ref{fig:lightcurve} shows the local $p$-values for all periods and both profiles.

For the stacked searches, the duration-weighted and GeV-fluence-weighted box profiles yield ${\rm TS}=1.99$ and 2.10, respectively, while the corresponding Gaussian profiles yield ${\rm TS}=1.01$ and 1.05. Table~\ref{tab:ul_results} lists the 90\% CL upper limits on the $\nu_\mu+\bar{\nu}_\mu$ flux normalization at 1~TeV for fixed power-law indices $\Gamma=2.0$, 2.5, and 3.0, using the flux normalization defined in \cref{eq:stack_flux_norm}. For each profile shape, the two weighting prescriptions yield similar TS values and flux upper limits.

IceCube alert IC201120A~\cite{IceCube:201120A_GCN} occurred during the thirteenth GeV-active period, as marked in Figure~\ref{fig:lightcurve}. Cygnus~X-3 lies within the alert's 90\% localization region, at an angular separation of $0.46^\circ$ from the best-fitting direction of the alert. Background trials using the sample of 312 alerts give a chance-coincidence probability of $2.5\times10^{-3}$ for at least one alert to fall within the selected GeV-active periods and within $0.46^\circ$ of Cygnus~X-3, following the trial procedure described in Appendix~\ref{app:alert_trials}. IC201120A is also included in the likelihood searches, so this chance-coincidence probability does not constitute independent evidence for neutrino emission from Cygnus~X-3.

\begin{table}[H]
	\centering
	\small
	\begin{threeparttable}
		\caption{Nominal 90\% CL upper limits for the four stacked GeV-active-period searches and the high-flux and low-flux orbital-phase searches within the 15 GeV-active periods. The flux-normalization limits, $\Phi_{0,\Gamma}^{90}$, are for the $\nu_\mu+\bar{\nu}_\mu$ flux at 1~TeV. The Jet-core model normalization limit for each temporal hypothesis $h$ is defined as $A_{\rm Jet\text{-}core}^{90,h}=n_{s,h}^{90}/N_h$, where $N_h$ is the expected signal yield for the nominal model under the corresponding temporal hypothesis. The last column reports $A_{\rm Jet\text{-}core}^{90,h}$ in units of $10^2$. Here, Box denotes the box-shaped temporal profile, and duration and fluence denote weighting by the period duration and measured GeV photon fluence, respectively.}
		\label{tab:ul_results}
		\vspace{6pt}
		\setlength{\tabcolsep}{5pt}
		\begin{tabular}{p{2.75cm}cccc}
			\toprule
			\multirow{2}{*}{Search hypothesis} & \multicolumn{3}{c}{$\Phi_{0,\Gamma}^{90}\,	(10^{-12}\,\mathrm{TeV^{-1}\,cm^{-2}\,s^{-1}})$}
			& \multirow{2}{*}{$A_{\rm Jet\text{-}core}^{90,h}\,(10^2)$} \\
			\cmidrule(lr){2-4}
			& $\Gamma=2.0$ & $\Gamma=2.5$ & $\Gamma=3.0$ & \\
			\midrule
			Box / duration      & 2.23 & 8.42 & 11.3 & 2.1 \\
			Box / fluence       & 2.13 & 8.11 & 10.7 & 2.0 \\
			Gaussian / duration & 2.43 & 10.1 & 14.8 & 2.1 \\
			Gaussian / fluence  & 2.34 & 9.75 & 13.9 & 2.0 \\
			\midrule
			High-flux interval  & 1.10 & 4.29 & 6.91 & 1.1 \\
			Low-flux interval   & 5.11 & 19.0 & 27.6 & 5.0 \\
			\bottomrule
		\end{tabular}
	\end{threeparttable}
\end{table}

\subsection{Neutrino searches in selected orbital-phase intervals}
\label{sec:results_pev}

For the PeV-selected orbital-phase searches, the high-flux interval yields ${\rm TS}=0$, while the low-flux interval yields $\hat n_s=5.90$, $\hat\Gamma=1.98$, and ${\rm TS}=5.02$, with a local $p$-value of 0.032. After a trials correction for the two searches based on 10,000 background trials, the $p$-value is 0.056. The excess is therefore not statistically significant. The corresponding flux upper limits for the two intervals are listed in Table~\ref{tab:ul_results}, assuming a constant neutrino flux within each selected orbital-phase interval during the GeV-active periods.

To examine the neutrino search results under orbital-phase selections based on other wavebands, we also perform searches within the same 15 GeV-active periods using high-flux and low-flux intervals defined from the \emph{Fermi}-LAT and MAXI orbital light curves. After a trials correction for the two phase intervals of each light curve, the $p$-values are 0.13 for \emph{Fermi}-LAT and 0.092 for MAXI. Table~\ref{tab:orbital_phase_results} summarizes the results of all six searches. The additional phase intervals are defined in~\ref{app:gev_maxi_phase}.

\begin{figure}[H]
	\centering
	\includegraphics[width=\columnwidth]{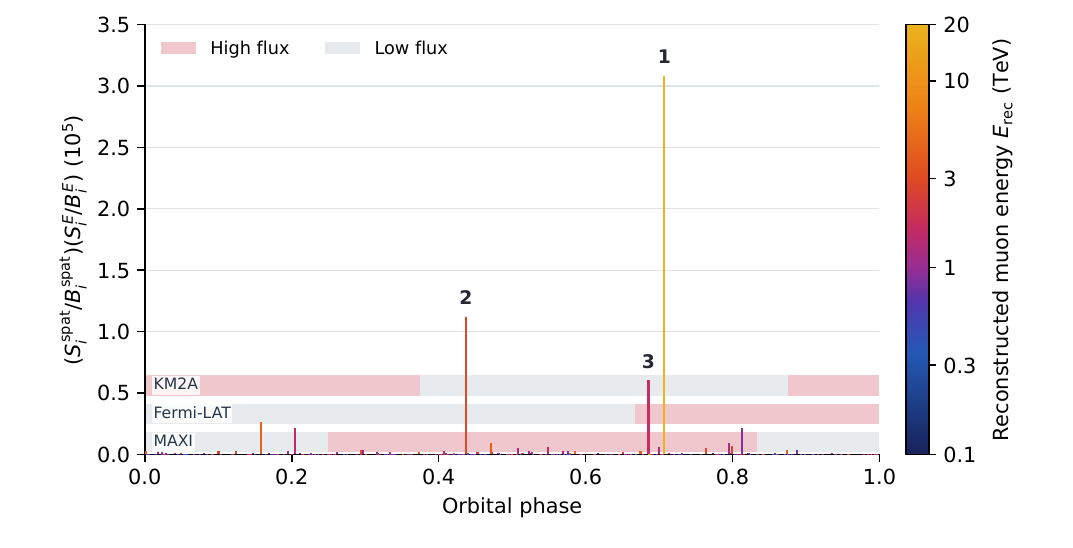}
	\caption{Spatial and energy signal-to-background PDF ratios versus orbital phase for IceCube track events with reconstructed directions within $3^\circ$ of Cygnus~X-3 during the 15 GeV-active periods. The vertical lines show $(S_i^{\rm spat}/B_i^{\rm spat})(S_i^{\rm ener}/B_i^{\rm ener})$, evaluated at $\Gamma=2$ without the temporal PDF term, with colours indicating the reconstructed muon energy $E_{\rm rec}$. Numbers 1--3 mark the three largest ratios. Pink and grey bands indicate the high- and low-flux orbital-phase intervals, respectively, for KM2A, \emph{Fermi}-LAT, and MAXI.}
	\label{fig:phase_spatial_energy_ratio}
\end{figure}

Among the six orbital-phase searches, the KM2A low-flux and MAXI high-flux searches yield the two largest TS values. Since their phase intervals overlap, we examine whether the same IceCube events contribute to both results. Figure~\ref{fig:phase_spatial_energy_ratio} shows the products of the spatial and energy signal-to-background PDF ratios at $\Gamma=2$ as a function of orbital phase. We further evaluate the event-level contributions to the log-likelihood ratio at the respective best-fitting parameters of the two searches. The same three events make the largest positive contributions in both searches, with the same ranking. Their reconstructed muon energies are 19.5, 2.95, and 1.66~TeV, respectively. The leading event is IC201120A, at an orbital phase of $\phi=0.707$. The two IceCube events previously reported by Koljonen et al.~\cite{Koljonen:2023xfn}, with reconstructed muon energies of 0.85 and 2.95~TeV in IceTracks-DR2, make the fourth- and second-largest positive contributions, respectively, in both the KM2A low-flux and MAXI high-flux searches.

\begin{table}[H]
	\centering
	\small
	\begin{threeparttable}
		\caption{Orbital-phase search results within the 15 GeV-active periods. The PeV-selected searches are primary, with additional searches based on the GeV and X-ray orbital light curves. The $p$-values are local to each interval. A dash indicates that the spectral index is unconstrained at $\hat n_s=0$.}
		\label{tab:orbital_phase_results}
		\vspace{6pt}
		\setlength{\tabcolsep}{2pt}
		\begin{tabular}{llccccc}
			\toprule
			Light curve & Flux & Phase $\phi$ & $\hat n_s$ & $\hat\Gamma$ & TS & Local $p$ \\
			\midrule
			KM2A      & High & $[7/8,1)\cup[0,3/8)$ & 0.00 & ---  & 0.00 & 1.0 \\
			& Low  & $[3/8,7/8)$          & 5.90 & 1.98 & 5.02 & 0.032 \\
			\midrule
			Fermi-LAT & High & $[2/3,1)$            & 2.34 & 1.55 & 3.24 & 0.066 \\
			& Low  & $[0,2/3)$            & 0.48 & 2.25 & 0.02 & 0.55 \\
			MAXI      & High & $[1/4,5/6)$          & 5.18 & 1.96 & 3.99 & 0.048 \\
			& Low  & $[0,1/4)\cup[5/6,1)$ & 0.00 & ---  & 0.00 & 1.0 \\
			\bottomrule
		\end{tabular}
	\end{threeparttable}
\end{table}

\subsection{Comparison with the Jet-core model}
\label{sec:jet_core_comparison}

Wei et al.~\cite{Wei:2025zkm} proposed three scenarios for the multiwavelength emission of Cygnus~X-3. Each scenario comprises a jet blob and an additional emission region. Scenario~A, the Jet-core model, includes a compact inner blob. Scenario~B, the stellar-wind model, includes an interaction region in the stellar wind, while Scenario~C, the Extended-jet model, includes a large-scale external shell. In contrast to Scenarios~B and C, the Jet-core model produces neutrinos in two compact emission regions, whose emission may respond more directly to changes in the source activity. We therefore use the neutrino spectrum predicted by this scenario for a model-dependent comparison with the upper limits from our time-dependent neutrino searches, under the temporal assumptions specified below.

We use the solid total neutrino spectrum for the Jet-core model shown in Figure~8(c) of Wei et al.~\cite{Wei:2025zkm}, which includes contributions from both the jet blob and the compact inner blob, with pion and muon cooling taken into account. The spectrum gives the all-flavor flux at Earth. Assuming an equal flavor ratio at Earth~\cite{IceCube:2015_flavor}, the $\nu_\mu+\bar{\nu}_\mu$ flux is
\begin{equation}
	\Phi_{\nu_\mu+\bar{\nu}_\mu}^{\mathrm{Jet\text{-}core}}(E_\nu) = \frac{1}{3}\Phi_{\nu,\mathrm{all}}^{\mathrm{Jet\text{-}core}}(E_\nu).
\end{equation}
We keep the spectral shape fixed and scale its normalization by a dimensionless factor $A_{\mathrm{Jet\text{-}core}}$, where $A_{\mathrm{Jet\text{-}core}}=1$ corresponds to the nominal model prediction. Since Wei et al. do not provide an explicit temporal profile for the predicted neutrino flux, we apply the temporal profiles adopted in our searches to the total neutrino spectrum.

 As a reference, we adopt the duration-weighted box hypothesis, which assumes a constant neutrino flux within the 15 GeV-active periods and zero flux otherwise. The expected number of detected tracks for the nominal Jet-core model is
\begin{equation}
	N_{\mathrm{pred}} = \sum_k T_{\mathrm{active},k} \int A_{\mathrm{eff}}^k(E_\nu,\delta_{\rm src}) \Phi_{\nu_\mu+\bar{\nu}_\mu}^{\mathrm{Jet\text{-}core}}(E_\nu)\,{\rm d}E_\nu \simeq 0.046.
	\label{eq:npred}
\end{equation}
Here, $T_{\mathrm{active},k}$ is the total good-run time of sample $k$ within the selected periods. This calculation corresponds to the duration-weighted box hypothesis. For each temporal hypothesis $h$, we calculate the nominal expected track yield $N_h$ using its corresponding temporal exposure. The 90\% CL upper limit on the Jet-core normalization is then
\begin{equation}
	A_{\mathrm{Jet\text{-}core}}^{90,h} = \frac{n_{s,h}^{90}}{N_h},
\end{equation}
where $n_{s,h}^{90}$ is the event-count upper limit obtained with the Jet-core spectral shape fixed. 

For the duration-weighted box search, we obtain a 90\% CL upper limit of $A_{\mathrm{Jet\text{-}core}}^{90}\simeq2.1\times10^2$, approximately two orders of magnitude above the nominal model prediction. The limits for all six temporal hypotheses are listed in Table~\ref{tab:ul_results}. All exceed the nominal normalization of unity, indicating that the current observations do not constrain the nominal Jet-core prediction under the temporal hypotheses considered. The corresponding upper-limit spectrum for the duration-weighted box search, obtained by scaling the nominal $\nu_\mu+\bar{\nu}_\mu$ spectrum by $A_{\mathrm{Jet\text{-}core}}^{90}$, is shown in Figure~\ref{fig:sed_models}.

\subsection{Constraints on proton acceleration in the corona}
\label{sec:yang_corona_constraints}

Yang et al.~\cite{Yang:2026cygx3} investigated whether protons accelerated in the corona of Cygnus~X-3 can account for the $\gamma$-ray emission observed by LHAASO while remaining consistent with existing neutrino limits. In their model, protons interact with coronal X-ray photons through $p\gamma$ interactions, producing high-energy neutrinos. Protons escaping from the corona subsequently interact with the surrounding gas and stellar photons through $pp$ and $p\gamma$ processes, respectively. The external $pp$ interactions mainly contribute to the sub-PeV $\gamma$-ray emission, whereas the external $p\gamma$ interactions can produce a spectral bump at PeV energies. For a fixed proton spectral shape and escape efficiency, the sub-PeV $\gamma$-ray flux depends on both the proton injection luminosity $L_p$ and the external gas column density $N_H$. Consequently, a lower $L_p$ can be compensated by a higher gas column density to reproduce the observed sub-PeV $\gamma$-ray flux. With the other relevant model parameters held fixed, both the coronal neutrino flux and the external $p\gamma$ $\gamma$-ray flux scale linearly with $L_p$.

The spherical Wolf--Rayet wind scenario considered by Yang et al. provides the highest external $pp$ interaction efficiency among the environments considered, yielding a minimum proton injection luminosity of $L_p=2\times10^{36}~\mathrm{erg\,s^{-1}}$ required to reproduce the observed sub-PeV $\gamma$-ray flux. Using the published IceCube neutrino flux limits~\cite{IceCube:2022xrb}, they inferred an upper bound of $L_p=5\times10^{37}~\mathrm{erg\,s^{-1}}$. These two luminosities correspond to the lower and the upper boundaries of both the outer $\gamma$-ray and the neutrino spectral ranges in their Figure~2, respectively.

Yang et al. calculated the neutrino spectrum using the coronal X-ray photon field in the high state. To compare their predictions with the published IceCube flux limits, they adopted a high-state duty cycle of $\zeta_{\rm duty}=0.4$ based on the LHAASO observations~\cite{LHAASO_CygX3} and assumed negligible neutrino emission outside the high state. The neutrino spectra shown in their Figure~2 are therefore time-averaged spectra. In our analysis, we divide these spectra by $\zeta_{\rm duty}$ to recover the high-state spectra and use the 15 GeV-active periods identified in Sect.~\ref{sec:GeV_information} as a proxy for the coronal high state. We adopt the duration-weighted box template, assuming a constant neutrino flux throughout these periods. We fix the spectral shape to that of the upper edge of the recovered high-state neutrino band and fit its normalization. With the other coronal parameters held fixed, the neutrino flux scales linearly with the proton injection luminosity $L_p$, allowing us to convert the 90\% CL normalization upper limit into an upper limit on $L_p$.

\begin{figure*}[t]
	\centering
	\includegraphics[width=0.98\textwidth]{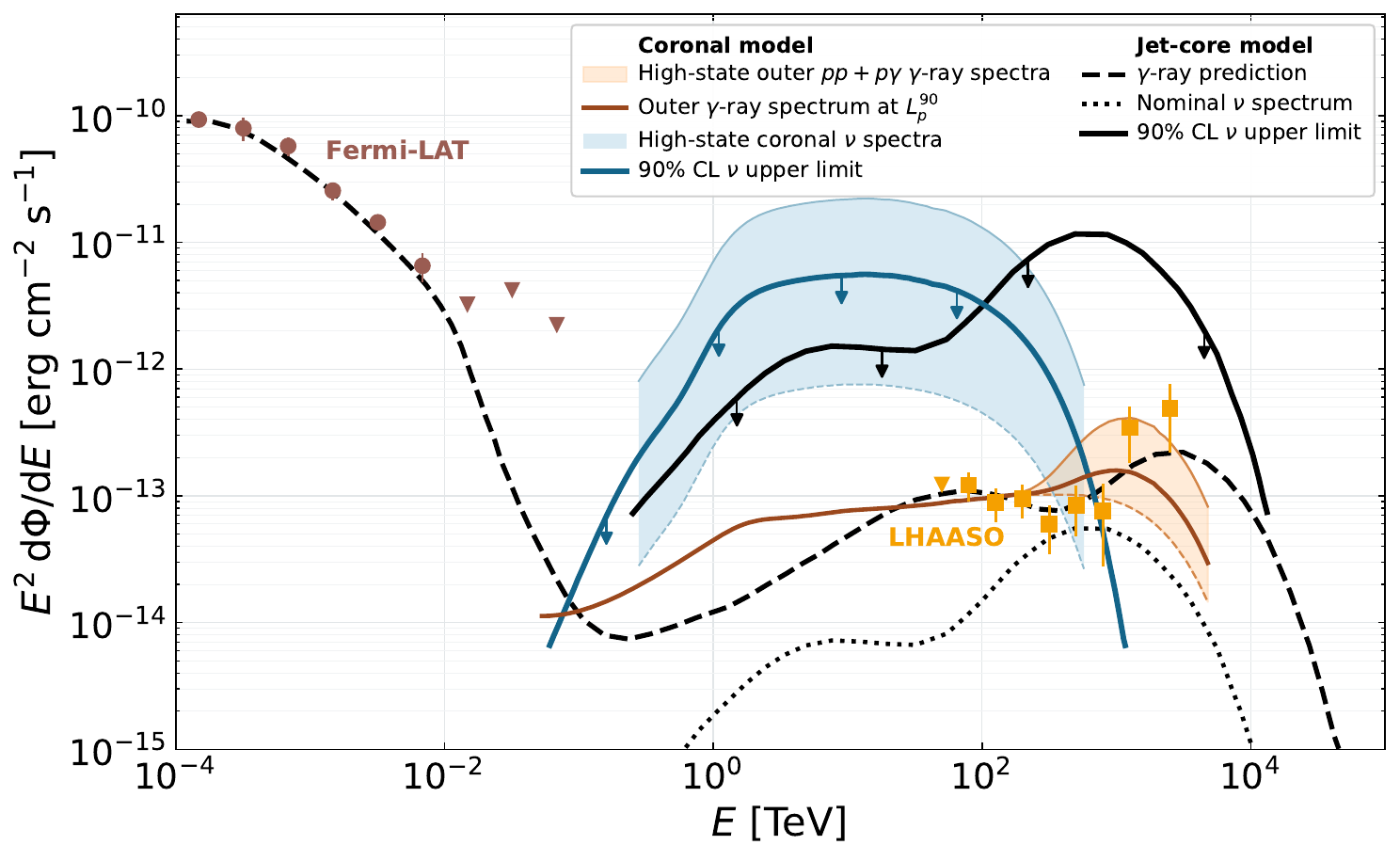}
	\caption{Multi-messenger spectral energy distribution of Cygnus~X-3. Brown circles and orange squares show the \emph{Fermi}-LAT and LHAASO $\gamma$-ray measurements reported by the LHAASO Collaboration~\cite{LHAASO_CygX3}, respectively. The black dashed and dotted curves show the Jet-core model $\gamma$-ray spectrum and the nominal $\nu_\mu+\bar{\nu}_\mu$ spectrum of Wei et al.~\cite{Wei:2025zkm}, respectively. 
	The orange and blue shaded regions show the high-state outer $pp+p\gamma$ $\gamma$-ray spectra and the high-state coronal $\nu_\mu+\bar{\nu}_\mu$ spectral range of Yang et al.~\cite{Yang:2026cygx3}, respectively, for proton injection luminosities ranging from $2\times10^{36}$ to $5\times10^{37}~{\rm erg\,s^{-1}}$. The high-state neutrino spectra are obtained by dividing their time-averaged spectra by the duty cycle $\zeta_{\rm duty}=0.4$. The black and blue solid curves with downward arrows show the 90\% CL neutrino upper limits obtained from our duration-weighted box search for the Jet-core and coronal models, respectively. The brown solid curve shows the reconstructed high-state outer $pp+p\gamma$ $\gamma$-ray spectrum of the coronal model at $L_p^{90}=1.26\times10^{37}~{\rm erg\,s^{-1}}$.}
	\label{fig:sed_models}
\end{figure*}

The duration-weighted box search yields a 90\% CL upper limit of $L_p^{90}=1.26\times10^{37}~\mathrm{erg\,s^{-1}}$, approximately one quarter of the upper bound derived by Yang et al. The corresponding upper-limit spectrum, together with the high-state neutrino spectral band of Yang et al., is shown in Figure~\ref{fig:sed_models}. Under the adopted temporal hypothesis and fixed coronal parameters, this limit constrains the higher-luminosity portion of the model range while remaining above the minimum proton luminosity required in the spherical Wolf--Rayet wind scenario. %\lrl{For comparison, we perform a time-integrated search using 14 years of IceCube data and the time-averaged neutrino spectrum of Yang et al. The resulting upper limit on the proton injection luminosity is $L_p^{90}=1.29\times10^{37}~\mathrm{erg\,s^{-1}}$. Accounting for the different assumed durations of the high state, the duration-weighted box search yields a neutrino fluence upper limit approximately 32\% lower than that from the time-integrated search.}

The constraint on $L_p$ also has implications for the $\gamma$-ray emission produced by escaping coronal protons. Following the model prescription of Yang et al.~\cite{Yang:2026cygx3}, we assume that the external $pp$ contribution remains fixed through an adjustment of the gas column density, while the external $p\gamma$ contribution scales linearly with $L_p$ for fixed proton escape properties, stellar photon field, and interaction geometry. Under these assumptions, the difference between the upper and lower boundaries of the high-state outer $\gamma$-ray spectra arises solely from the external $p\gamma$ contribution. We therefore reconstruct the total external $\gamma$-ray spectrum corresponding to $L_p^{90}$ by linearly interpolating in flux between these two boundaries. As shown in Figure~\ref{fig:sed_models}, the reconstructed spectrum falls below the central flux values of the observed PeV $\gamma$-ray bump. Under the adopted model and temporal assumptions, protons accelerated in the corona alone may not account for the observed PeV $\gamma$-ray bump.

\section{Discussion and conclusion}
\label{sec:discussion}

Motivated by the LHAASO observations of variable PeV $\gamma$-ray emission from Cygnus~X-3, we searched for neutrino emission using 14 years of IceCube track data. Neither the searches during the GeV-active periods nor those incorporating orbital-phase selections yielded a statistically significant neutrino excess. IceCube alert IC201120A occurred during one of the GeV-active periods, with Cygnus~X-3 lying within its 90\% localization region. The probability of finding at least one alert within the selected GeV-active periods and within an angular separation of $0.46^\circ$ from Cygnus~X-3 by chance is estimated to be $2.5\times10^{-3}$. Since IC201120A is also included in our likelihood searches, the alert coincidence and the likelihood results are not statistically independent.

The recent IceCube Collaboration study~\cite{IceCube:2026xrb} also found no significant neutrino excess from Cygnus~X-3 in searches based on multiwavelength light curves and orbital periodicity. Their periodic search tests for neutrino emission modulated at the known orbital period without assuming a specific emission phase. In contrast, motivated by the LHAASO observations, we search for neutrino emission during GeV-active periods and further examine orbital-phase intervals defined by the PeV $\gamma$-ray orbital light curve. In this way, we exploit additional observational information to guide our neutrino searches.

The present data provide no statistically significant evidence for an orbital-phase dependence of the neutrino emission. Whether neutrino emission follows the observed orbital modulation of the PeV $\gamma$-rays depends on the underlying hadronic emission scenario. Future phase-resolved neutrino measurements, together with measurements of the orbital modulation in the X-ray, GeV, and PeV $\gamma$-ray bands, could help constrain the sites and mechanisms of hadronic interactions in Cygnus~X-3.

The absence of a significant neutrino excess does not exclude a hadronic origin of the PeV $\gamma$-ray emission. For the Jet-core model of Wei et al.~\cite{Wei:2025zkm}, our neutrino flux upper limit remains about two orders of magnitude above the nominal model prediction under the adopted temporal hypothesis. The present observations are therefore insufficient to test this prediction.

For the coronal model of Yang et al.~\cite{Yang:2026cygx3}, both the coronal neutrino emission and the external $p\gamma$ contribution to the PeV $\gamma$-ray emission depend on the proton injection luminosity. Unlike the sub-PeV $\gamma$-ray emission from external $pp$ interactions, the coronal neutrino emission provides a constraint on the proton injection luminosity independent of the external gas column density when the other coronal parameters are held fixed. Our 90\% CL upper limit on the proton injection luminosity of $1.26\times10^{37}~\mathrm{erg\,s^{-1}}$ is approximately one quarter of the upper bound inferred by Yang et al. from previous IceCube flux limits. Under the adopted model assumptions, the $\gamma$-ray spectrum reconstructed at this upper limit falls below the central flux values of the observed PeV $\gamma$-ray bump, suggesting that protons accelerated in the corona alone may not account for this emission.

Greater neutrino exposure and improved temporal templates informed by multiwavelength observations and theoretical predictions could enhance the sensitivity of future neutrino searches for Cygnus~X-3. A significant neutrino detection or more stringent flux upper limits would provide stronger constraints on hadronic emission models and help clarify the origin of the observed PeV $\gamma$-ray emission.

\Acknowledgements{H. N. He acknowledges support from the National Natural Science Foundation of China (NSFC; grant No. 12321003), the National SKA Program of China (No. 2025SKA0110104), NSFC grants Nos. 12173091 and 12333006, the Project for Young Scientists in Basic Research of the Chinese Academy of Sciences (No. YSBR-061), and the Strategic Priority Research Program of the Chinese Academy of Sciences (No. XDB0550400). 
The authors used GPT-6.2 Sol for manuscript editing and code optimization. All AI-assisted outputs were verified by the authors, who take full responsibility for the accuracy, integrity, and originality of the manuscript.}
\InterestConflict{The authors declare that they have no conflict of interest.}

\section*{Data availability}

The IceTracks-DR2 muon-track data and detector response files are publicly available from the IceCube Neutrino Observatory through Harvard Dataverse at \url{https://doi.org/10.7910/DVN/MMIIZA}. The \emph{Fermi}-LAT photon and spacecraft data used in this work are publicly available from the Fermi Science Support Center at \url{https://fermi.gsfc.nasa.gov/ssc/data/access/}. The derived light curves, active-period intervals, and analysis results are available from the corresponding author upon reasonable request.


\bibliographystyle{scpma}
\bibliography{example} % if your bibtex file is called example.bib

\appendix
\section{Statistical trial procedures}
\label{app:trial_procedures}

We estimate $p$-values from pseudo-experiments using the finite-trial estimator
\begin{equation}
p = \frac{N_{\rm pass}+1}{N_{\rm trials}+1},
\label{eq:finite_trials}
\end{equation}
where $N_{\rm trials}$ is the total number of trials and $N_{\rm pass}$ is the number satisfying the relevant criterion.

\subsection{Background trials for the likelihood searches}
\label{app:individual_trials}

We generate 10,000 background-only pseudo-experiments for the individual-period searches. In each trial, event arrival times are reassigned uniformly over the good-run intervals of their respective detector samples. We recalculate the right ascensions while preserving the event directions in local detector coordinates. At the geographic South Pole, this procedure changes the right ascension while leaving the declination unchanged~\cite{IceCube:2011anisotropy,IceCube:2016NToO}. Using the same randomized dataset in each trial, we perform all 30 likelihood fits for the 15 active periods and two temporal profiles, including all events in each detector sample and applying the same parameter constraints as for the observed data. For each period and profile, the local $p$-value is calculated using \cref{eq:finite_trials}, with $N_{\rm pass}$ counting the trials in which the corresponding TS is greater than or equal to the observed value. 
To account for the 30 searches across the 15 active periods and two temporal profiles, we compare the largest observed TS with the maximum TS across all 30 fits in each background trial. Of the 10,000 trials, 4,607 yield a maximum TS at least as large as the observed maximum, giving a post-trials $p$-value of 0.46 using \cref{eq:finite_trials}.

For the two PeV-selected orbital-phase searches, we generate 10,000 background-only pseudo-experiments using the same randomization procedure. We fit both phase templates in each trial and calculate the local $p$-values as described above. To account for the two searches, we compare the maximum TS in each trial with the observed maximum of 5.02. This value is reached or exceeded in 561 trials, giving a post-trials $p$-value of 0.056 using \cref{eq:finite_trials}.

\subsection{Chance-coincidence test for IC201120A}
\label{app:alert_trials}

We construct a sample of 312 public IceCube track alerts over MJD~55694.4--59722.8, from the beginning of IceCat-1 to the end of the IceTracks-DR2 observation period. The sample combines 275 alerts in IceCat-1\footnote{\url{https://doi.org/10.7910/DVN/SCRUCD}}~\cite{IceCat1:2023} with 37 subsequent Gold and Bronze alerts from the public GCN archive\footnote{\url{https://gcn.gsfc.nasa.gov/amon_icecube_gold_bronze_events.html}}. We use the observed angular separation of $0.46^\circ$ between the best-fitting direction of IC201120A and Cygnus~X-3 as the spatial threshold.

We generate $100{,}000$ pseudo-experiments, each containing 312 alerts. In each trial, the declination of every alert is kept fixed, its right ascension is drawn uniformly from $0^\circ$ to $360^\circ$, and its arrival time is drawn independently and uniformly over the IceCube good-run intervals within the selected MJD range. A trial passes if at least one alert arrives during a predefined GeV-active period and lies within $0.46^\circ$ of Cygnus~X-3. This criterion is met in 246 trials, giving a chance-coincidence probability of $2.5\times10^{-3}$ using \cref{eq:finite_trials}. This probability accounts for all 312 alerts and is conditional on the adopted source position and active-period definition.

\section{Orbital-phase searches using Fermi-LAT and MAXI light curves}
\label{app:gev_maxi_phase}

We digitize the normalized \emph{Fermi}-LAT (0.1--100~GeV) and MAXI (2--20~keV) orbital light curves in Figure~2(b) of the LHAASO study~\cite{LHAASO_CygX3}, reconstructing each in 12 equal-width phase bins. The mean normalized fluxes are approximately 0.537 for \emph{Fermi}-LAT and 0.770 for MAXI. For each light curve, bins with flux above its mean define the high-flux interval, and the remaining bins define the low-flux interval. The resulting phase boundaries are listed in Table~\ref{tab:orbital_phase_results}. We retain the orbital phases as plotted in Figure~2(b) and use the same orbital ephemeris and phase-zero convention as in the PeV-selected searches (\cref{eq:orbital_ephemeris}) to assign phases to IceCube events.

We apply these intervals to the same 15 GeV-active periods using the temporal signal PDF in \cref{eq:GeV_PeV_phase_tpdf}, with the corresponding phase indicator. For each light curve, we estimate the local $p$-values and correct for the two phase searches using 10,000 background-only trials, following the procedure described in \ref{app:individual_trials}.

%\begin{thebibliography}{99}
%\end{thebibliography}

%%%%%%%%%%%%%%%%%%%%%%%%%%%%%%%%%%%%%%%%%%%%%%%%%%

%%%%%%%%%%%%%%%%% APPENDICES %%%%%%%%%%%%%%%%%%%%%

% Don't change these lines
\end{multicols}
\end{document}